\documentclass[letterpaper,preprint,amsmath,amssymb,aps,superscriptaddress,nofootinbib]{revtex4}
\usepackage{graphicx}
\usepackage[english]{babel}
\usepackage{times}

\setcitestyle{numbers,round,comma}

\makeatletter
\def\section@preprintsty{\@startsection{section}{1}{\z@}
  {5mm \@plus1ex \@minus .2ex}{2mm}{\normalfont\large\bfseries}}
\def\subsection@preprintsty{\@startsection{subsection}{2}{\z@}
  {4mm \@plus1ex \@minus .2ex}{1.5mm}{\normalfont\normalsize\bfseries}}
\def\@hangfrom@section#1#2#3{\@hangfrom{#1#2}#3}
\def\@hangfroms@section#1#2{#1#2}
\def\@hangfrom@subsection#1#2#3{\@hangfrom{#1#2}#3}
\def\@hangfroms@subsection#1#2{\noindent#1#2}

\long\def\@makecaption#1#2{
  \par\vskip\abovecaptionskip
  \begingroup\small\rmfamily\leftskip\z@\rightskip\z@\parfillskip\z@\@plus1fil
   \noindent\textbf{#1.}\ #2\par\endgroup
  \vskip\belowcaptionskip}
\makeatother

\begin{document}
\title{Sub-nanosecond reset time and timing jitter in superconducting Fe(Te,Se) microbridge photodetectors above 10~K}
\author{Aswini~K.~Pattanayak}
\affiliation{Department of Electrical Engineering and Computer Science, Syracuse University, Syracuse, New York 13244, USA}
\affiliation{Institute for Quantum \& Information Sciences, Syracuse University, Syracuse, New York 13244, USA}
\author{Jagi~Rout}
\affiliation{Department of Electrical Engineering and Computer Science, Syracuse University, Syracuse, New York 13244, USA}
\author{Ethan~G.~Arnault}
\affiliation{Department of Electrical Engineering and Computer Science, Syracuse University, Syracuse, New York 13244, USA}
\affiliation{Institute for Quantum \& Information Sciences, Syracuse University, Syracuse, New York 13244, USA}
\author{Sathwik~Bharadwaj}
\affiliation{Department of Physics, Worcester Polytechnic Institute, Worcester, Massachusetts 01609, USA}
\author{Pankaj~K.~Jha}
\email[Correspondence and requests for materials should be addressed to P.K.J.: ]{pkjha@syr.edu}
\affiliation{Department of Electrical Engineering and Computer Science, Syracuse University, Syracuse, New York 13244, USA}
\affiliation{Institute for Quantum \& Information Sciences, Syracuse University, Syracuse, New York 13244, USA}
\begin{abstract}
Superconducting nanowire single-photon detectors (SNSPDs) offer near-unity system detection efficiency, nanosecond reset times, picosecond timing jitter, and ultralow dark-count rates, but their few-kelvin operation demands cryogenics that dominate system size, weight, and power. Higher-transition-temperature superconductors could relax this requirement. Here, we demonstrate fast photodetection above liquid-helium temperature in an exfoliated, hexagonal boron nitride (\textit{h}BN)-encapsulated microbridge of the iron-based superconductor Fe(Te,Se). Under pulsed 531~nm illumination, the device self-resets without latching across the tested bias range, with average reset times of 206~ps at 3.7~K and 268~ps at 10.1~K. The minimum timing jitter, 115~ps at 3.7~K, rises to 370~ps at 10.1~K, qualitatively consistent with a photo-induced electrothermal-instability model. Power-dependent switching statistics show that, in its present geometry, the device is an energy-threshold switch rather than a single-photon detector. These results identify iron-based superconductors as candidates for fast photodetectors with simpler, lower-power cryocoolers.
\par\medskip
\noindent{\small\raggedright \textbf{KEYWORDS:} Fe(Te,Se), iron-based superconductor, superconducting photodetector, 2D materials, reset time, timing jitter\par}
\end{abstract}
\maketitle
\par\bigskip

Superconducting photodetectors combine near-unity detection efficiency~\cite{Reddy2020}, picosecond timing resolution~\cite{Korzh2020}, low dark-count rates~\cite{Chiles2022}, and nanosecond reset times~\cite{EsmaeilZadeh2021}, making them central to quantum communication and ultrasensitive optical detection.
Superconducting nanowire single-photon detectors (SNSPDs)~\cite{Goltsman2001}, transition-edge sensors~\cite{Irwin1995,Lita2008}, and microwave kinetic inductance detectors~\cite{Day2003} are mainly built from conventional superconductors with a low critical temperature ($T_c$), such as NbN, WSi, and Al, and typically operate at or below about 4~K~\cite{EsmaeilZadeh2021}.
Reaching these temperatures requires closed-cycle cryocoolers or liquid-helium systems, which add cost and footprint and often dominate the size, weight, and power budget of the detector platform.
This cryogenic burden is especially limiting for SNSPDs, which are used in quantum key distribution and deep-space laser communication~\cite{EsmaeilZadeh2021,Hadfield2009,Wollman2024} as well as in luminescence detection and satellite laser ranging~\cite{Gemmell2013,Li2016}.
Raising the operating temperature of a superconducting photodetector would substantially relax these requirements, motivating a search for superconductors with a higher $T_c$.
In cuprates, whose $T_c$ can exceed 77~K~\cite{Wu1987}, nanowires patterned from exfoliated Bi$_2$Sr$_2$CaCu$_2$O$_{8+x}$ flakes have detected single telecom photons at 20--25~K, but with rough efficiency estimates of only 0.033\% (lower bound, 20~K) to ${\approx}1.5\%$ (25~K), rising above 10\% at 16~K~\cite{Charaev2023,Merino2023}. Detectors made from magnesium diboride (MgB$_2$), a fully gapped two-gap superconductor with $T_c \approx 39$~K~\cite{Nagamatsu2001,Szabo2001}, have progressed from meanders~\cite{Shibata2013} to nanowires with a 130~ps relaxation time~\cite{Cherednichenko2021} and large-area microwires with single-photon sensitivity up to 20~K~\cite{Charaev2024}.
These advances show that photodetection with high-temperature superconductors is feasible, but high efficiency at elevated temperatures remains an open challenge, motivating the exploration of other material families.

Iron-based superconductors are natural candidates~\cite{Kamihara2008,Paglione2010}.
Since the discovery of superconductivity in the PbO-type $\alpha$-FeSe structure~\cite{Hsu2008}, iron telluride selenide, Fe(Te,Se), has emerged as a system with a nodeless $s_{\pm}$-wave pairing symmetry~\cite{Hanaguri2010,Homes2010,Miao2012}.
In bulk crystals, Fe(Te,Se) has a $T_c$ of about 13--15~K~\cite{Yeh2008,Sales2009,VelascoSoto2013,Tsurkan2011}.
Fe(Te,Se) crystals consist of layers held together by weak van der Waals forces, so thin flakes can be mechanically exfoliated~\cite{Huang2015}.
Exfoliated flakes remain superconducting down to thicknesses of 5--12~nm, depending on composition~\cite{Yue2016,Tang2019}, and exfoliation circumvents the epitaxy, lattice-matching, and stoichiometry-control challenges of thin-film growth~\cite{Tang2019,Haindl2014}.
Iron-based superconducting nanowires~\cite{Pagano2020} and FeTe$_{0.5}$Se$_{0.5}$ hot-electron bolometers~\cite{Zhang2015APMC} have been fabricated as detector candidates, but only their electrical transport, noise, and thermal properties have been reported. Infrared photoresponse with nanosecond-scale bolometric relaxation has been observed in Fe-shunted Ba(Fe,Co)$_2$As$_2$ microbridges~\cite{Rehm2013}, and a slow bolometric photocurrent has been mapped in Fe(Te,Se) flakes by near-field nanoscopy~\cite{Jing2025}. Whether Fe(Te,Se), or any iron-based superconductor, can operate as a fast, self-resetting switching photodetector above liquid-helium temperature has therefore remained open.

\begin{figure}[p]
\centering
\includegraphics[width=\linewidth]{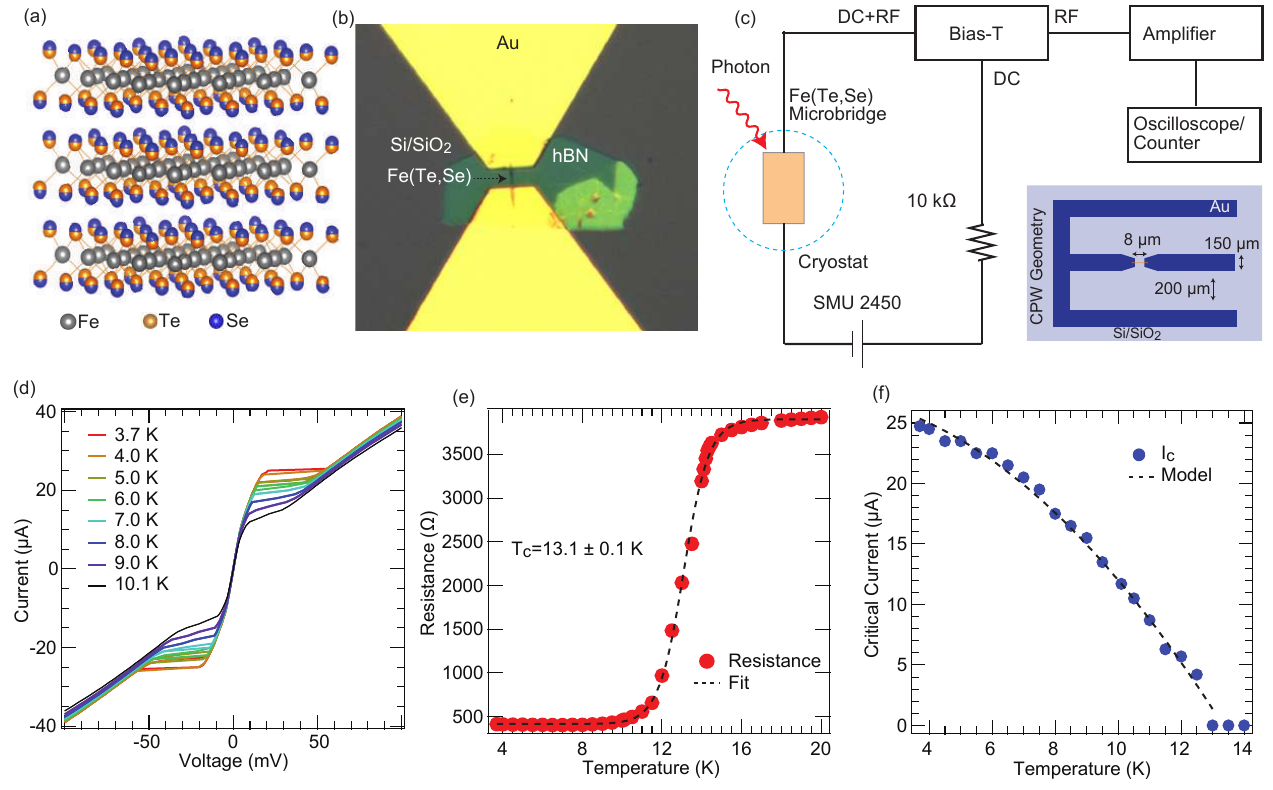}
\caption{\textbf{Fe(Te,Se) microbridge photodetector: material, device
geometry, readout, and electrical characterization.} (a) Layered crystal
structure of Fe(Te,Se). Fe atoms (gray) are tetrahedrally coordinated by
a mix of tellurium (Te) and selenium (Se) atoms, colored orange and
blue, which randomly occupy the same lattice sites. (b) Optical micrograph of the device. The active Fe(Te,Se) microbridge
(blue) is protected by a layer of hexagonal boron nitride (\textit{h}BN) and contacted by gold (Au) electrodes on a silicon/silicon dioxide substrate. (c) Schematic of the electrical readout circuit: a source-measure unit (SMU) with a series bias resistor, a bias tee, an amplifier, and an oscilloscope or time
tagger. Inset: coplanar-waveguide (CPW) contact geometry; the 8~$\mu$m electrode
gap sets the microbridge length. (d) Current--voltage
characteristics of the microbridge measured from 3.7~K to 10.1~K. (e)
Resistance versus temperature with a logistic fit ($T_c = 13.1 \pm 0.1$~K). (f) Critical current $I_c$ (blue symbols) as a function of $T$, extracted from the current--voltage curves; the dashed
line is a fit to $I_c(T) = I_c(0)\left[1 - (T/T_c)^2\right]^p$ with $I_c(0) = 27.2$~$\mu$A, $T_c = 13.3$~K, and $p = 0.97$.}
\label{fig:fig1}
\end{figure}

\begin{figure}[p]
\centering
\includegraphics[width=\linewidth]{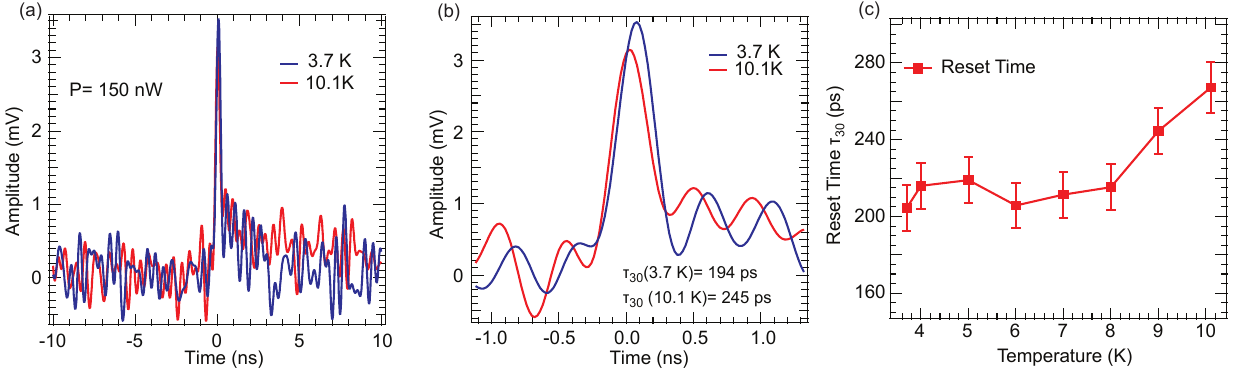}
\caption{\textbf{Sub-nanosecond switching photoresponse and reset dynamics.}
(a) Oscilloscope traces of the photoresponse voltage pulse from
the Fe(Te,Se) microbridge, recorded at $T = 3.7$~K (blue) and
$T = 10.1$~K (red) at an average optical power of $P = 150$~nW and a bias of $I_b = 0.9\,I_c$. Traces are
shown over a $\pm 10$~ns window. (b) Zoomed view of the pulses for
3.7~K and 10.1~K. For these representative single-shot traces, the reset time (the time for the amplitude to fall to 30\% of its peak) is $\tau_{30} \approx 194$~ps at 3.7~K and $\tau_{30} \approx 245$~ps at 10.1~K; averaged values across many pulses are shown in (c). The periodic modulation superimposed on the pulse is attributed to residual ringing, likely caused by an impedance mismatch on the cold side of the transmission line.
(c) Temperature dependence of the average reset time $\tau_{30}$ from $3.7$~K to 10.1~K at $I_b = 0.9\,I_c$ (red squares). Error bars are the standard error of the mean over the pulses averaged at each temperature.}
\label{fig:fig2}
\end{figure}

\begin{figure}[p]
\centering
\includegraphics[width=\linewidth]{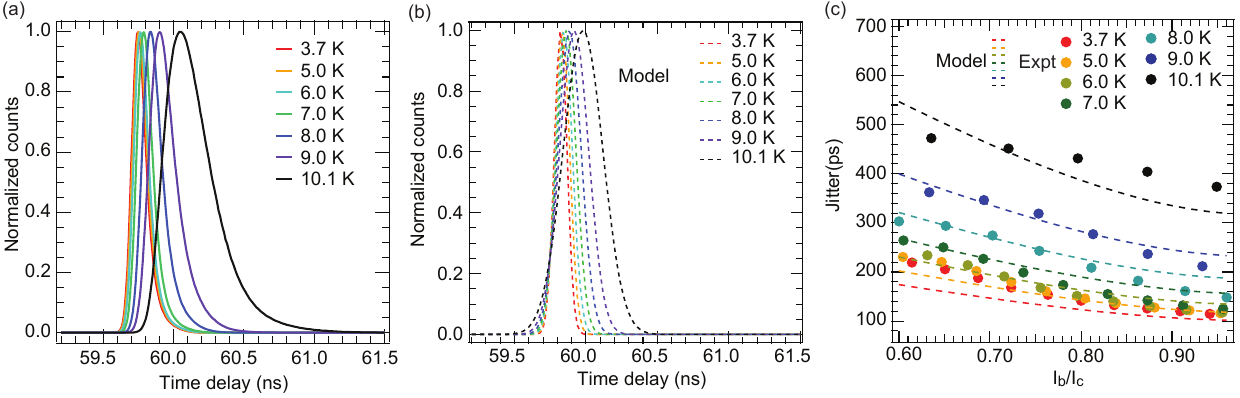}
\caption{\textbf{Timing jitter of the Fe(Te,Se) microbridge from 3.7~K to
10.1~K.} (a) Normalized pulse arrival-time histograms recorded with the time tagger (10~ps bins) at 3.7, 5.0, 6.0, 7.0, 8.0, 9.0,
and 10.1~K, each taken at a bias of $0.9\,I_c$. The distributions broaden and their centers shift to longer delays as the temperature increases, consistent with slower growth of the electrothermal instability (smaller $\lambda$) as $T$ approaches $T_c$. (b) Normalized pulse arrival-time distributions calculated from the
model of
eqs~\ref{eq:delay}--\ref{eq:jitter-fit}, using the values of $J_0$
and $r$ obtained by fitting the measured jitter, shown for the same
temperatures as in (a). (c) Measured jitter (symbols; full width at half maximum, FWHM) and model fit (dashed lines) as a function of normalized bias current $I_b/I_c$. At every temperature, the jitter decreases monotonically with increasing
bias up to ${\approx}0.95\,I_c$, reaching ${\approx}115$~ps at 3.7~K.}
\label{fig:fig3}
\end{figure}

\begin{figure}[p]
\centering
\includegraphics[width=1.0\linewidth]{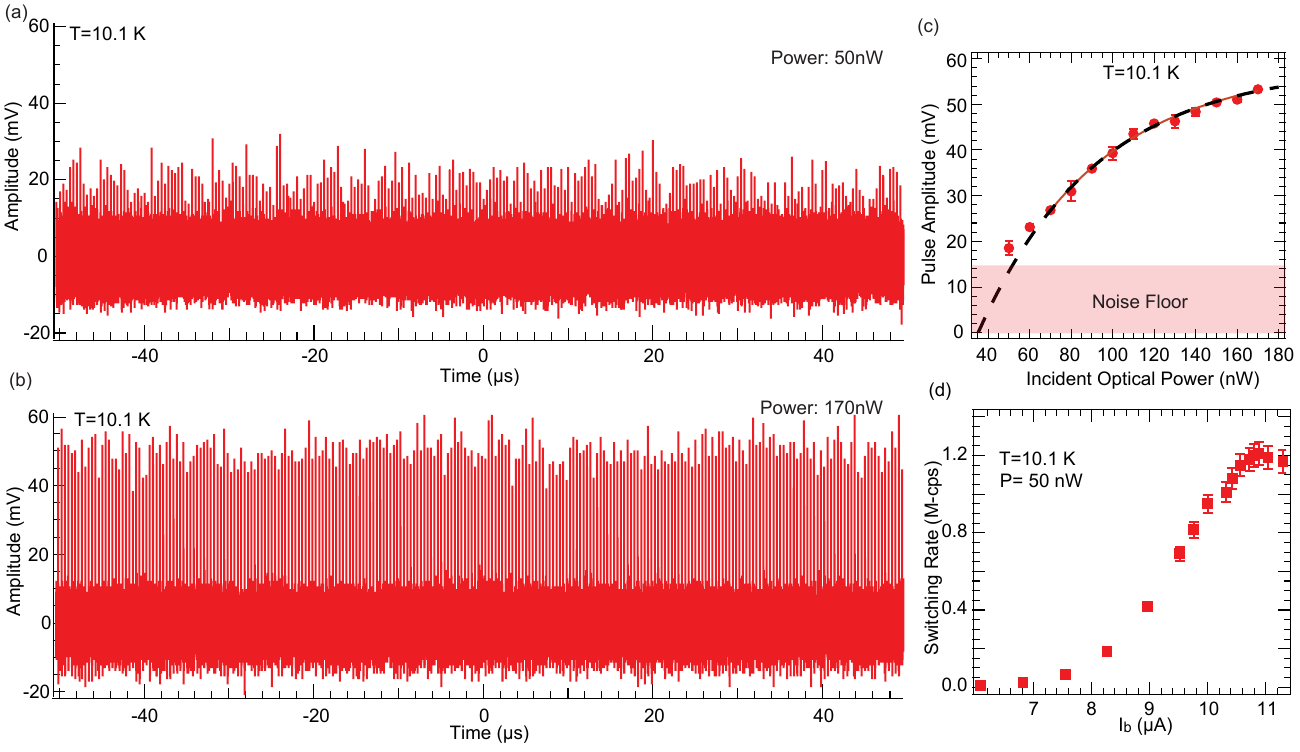}
\caption{\textbf{Power dependence of the switching response and bias dependence of the switching rate.} (a), (b) Raw oscilloscope time traces
recorded at $T = 10.1$~K for low (50~nW) and high (170~nW) average
optical power, respectively, over a 100~$\mu$s acquisition window. At 50~nW, about half of the pulses exceed the noise floor, whereas at 170~nW nearly every laser pulse produces a photoresponse. (c) Dependence of the photoresponse amplitude on the average optical
power at 10.1~K. The dashed line is an empirical fit to a saturating
exponential. The shaded band marks the noise floor (${\approx}14.5$~mV) set by the amplifier chain. (d) Switching rate as a
function of bias current $I_b$ at $T = 10.1$~K, for an average optical power of 50~nW. The time-tagger trigger level was set above the noise level at its input.}
\label{fig:fig4}
\end{figure}

Here, we address this question. We fabricate an Fe(Te,Se) microbridge, a narrow superconducting channel between two electrodes, from a mechanically exfoliated flake encapsulated in hexagonal boron nitride (\textit{h}BN; Figure~\ref{fig:fig1}).
When biased near its critical current, the microbridge transiently switches to a resistive state upon absorbing photons, producing a voltage pulse.
Under pulsed 531~nm illumination, the device resets on its own, without a shunt resistor or an added series inductor, with a reset time of 206~ps at 3.7~K (Figure~\ref{fig:fig2}) and a timing jitter as low as ${\approx}115$~ps (Figure~\ref{fig:fig3}), and it operates up to at least 10.1~K. A simplified photo-induced electrothermal-instability model qualitatively captures the bias and temperature dependences of the jitter. Power-dependent switching statistics (Figure~\ref{fig:fig4}) show that, in its present geometry, the device is not a single-photon detector but an energy-threshold switch that responds when roughly $10^{4}$ or more photons are absorbed per pulse.

Fe(Te,Se) has a PbO-type tetragonal structure of stacked Te/Se--Fe--Te/Se layers~\cite{Hsu2008,Tsurkan2011} (Figure~\ref{fig:fig1}a). Fe(Te,Se) combines a relatively high $T_c$, a short coherence length~\cite{VelascoSoto2013}, and a high normal-state resistivity~\cite{Sales2009}. The short coherence length and high resistivity favor a low switching threshold~\cite{Natarajan2012}, while the larger superconducting gap of Fe(Te,Se) (relative to conventional low-$T_c$ materials) lowers the kinetic inductance per square at a given sheet resistance~\cite{Annunziata2010}, favoring a fast electrical reset. As in our earlier work~\cite{Pattanayak2024}, we exfoliated thin, uniform flakes from a bulk FeTe$_{0.6}$Se$_{0.4}$ crystal to maximize sheet resistance and minimize the switching volume, transferred a flake onto pre-patterned Au electrodes in an N$_2$-filled glovebox, and capped it in situ with \textit{h}BN (Figure~\ref{fig:fig1}b; fabrication and measurement details are given in the Supporting Information, section S1). Atomic force microscopy (AFM) gives a flake thickness of 36~nm (Supporting Information, section S2).
Our photodetector (Device 1) is a straight microbridge with width $w \approx 0.9$--$1.0$~$\mu$m
and length $l = 8$~$\mu$m, set by the gap between the coplanar-waveguide (CPW) electrodes.
We designed the CPW electrodes with a 150~$\mu$m wide signal line and a 200~$\mu$m signal-to-ground gap for a 50~$\Omega$ impedance match (Figure~\ref{fig:fig1}c, inset). This geometry limits parasitic capacitance and allows the fast, transient photoresponse generated during photon-induced switching to be extracted efficiently. We current-biased the microbridge through a 10~k$\Omega$ resistor using a source-measure unit (SMU). A bias tee separated the radio-frequency (RF) photoresponse from the direct-current (DC) bias; the RF signal was then amplified and recorded with an oscilloscope or a time tagger (Figure~\ref{fig:fig1}c).

Figure~\ref{fig:fig1}d shows the $I$--$V$ characteristics of the microbridge, measured with the SMU from 3.7 to 10.1~K. The traces show a steep low-resistance branch terminated by an abrupt switch to a resistive state, followed by a plateau in current and a linear resistive branch at higher bias. Because the photodetection geometry requires a two-probe configuration, the contact and wire-bond resistance gives the superconducting branch a finite slope; four-probe measurements on a separate \textit{h}BN-encapsulated Fe(Te,Se) flake show zero resistance in the superconducting state (Supporting Information, section S3). A logistic fit to $R(T)$ (Figure~\ref{fig:fig1}e) gives $T_c = 13.1 \pm 0.1$~K and a normal-state resistance $R_N \approx 3.9$~k$\Omega$. Subtracting the contact resistance $R_c \approx 0.4$~k$\Omega$, taken as the residual resistance below $T_c$ in Figure~\ref{fig:fig1}e, leaves a
microbridge resistance of ${\approx}3.5$~k$\Omega$. For an aspect ratio $l/w \approx 8.4$, this corresponds to a sheet resistance $R_{\square}
\approx 417$~$\Omega/\square$ and a resistivity $\rho \approx
1500$~$\mu\Omega\,$cm for a 36~nm thickness. This sheet resistance is comparable to those of the NbN~\cite{EsmaeilZadeh2021} and WSi~\cite{Marsili2013} films used in nanowire detectors.
Dual-sweep $I$--$V$ measurements at 3.7~K give a critical current $I_c = 24.8$~$\mu$A and a retrapping current, the current below which the device returns to the superconducting state, of $I_r = 21.8$~$\mu$A ($0.88\,I_c$); at 10.1~K, the two are nearly equal, indicating weak hysteresis~\cite{Kerman2009}.
The critical current decreases monotonically from 24.8~$\mu$A
at 3.7~K to 4.2~$\mu$A at 12.5~K and is no longer resolvable at and above 13~K (Figure~\ref{fig:fig1}f).
We fitted the data with $I_c(T) = I_c(0)\left[1 -
(T/T_c)^2\right]^p$, where $p$ is an empirical exponent characterizing the sharpness of the suppression near $T_c$. This gives $I_c(0) = 27.2 \pm 0.3$~$\mu$A, $T_c = 13.3 \pm 0.2$~K, and $p = 0.97 \pm 0.07$ (dashed line in Figure~\ref{fig:fig1}f), consistent with the $T_c$ obtained from $R(T)$.

Optical measurements on bulk Fe(Te,Se) reveal two superconducting gaps of about 2.5 and 5.1~meV, consistent with its multiband nature~\cite{Homes2010}. Specific-heat data on bulk Fe(Te,Se), described well by a single-band Bardeen--Cooper--Schrieffer (BCS) model, give $2\Delta_0/k_BT_c = 3.6$--$3.9$ (with $\Delta_0 \equiv \Delta(0)$ the zero-temperature gap), close to the BCS weak-coupling value of 3.53~\cite{Tsurkan2011}. For simplicity, we adopt a single effective gap. Applying the BCS ratio to the measured $T_c = 13.1$~K gives $\Delta_0 = 1.764\,k_BT_c = 1.99$~meV, comparable to the smaller optical gap. The energy of a 531~nm photon (2.33~eV) exceeds this gap by roughly three orders of magnitude, so each absorbed photon sets off a relaxation cascade that breaks hundreds of Cooper pairs. In a conventional SNSPD, the quasiparticles from a single photon form a hotspot~\cite{Goltsman2001,Semenov2001} that pushes the supercurrent into the regions on either side of it. Near the critical current, the current density there exceeds the critical value, and the resistive region extends across the full width of the nanowire. In our microbridge, switching instead requires many absorbed photons per pulse (Figure~\ref{fig:fig4}). Once the channel switches, its resistance quickly grows far above 50~$\Omega$, diverting the bias current out of the microbridge into the 50~$\Omega$ readout. This produces a voltage pulse across the load, which is amplified and recorded as the photoresponse.

We illuminated the microbridge with 68~ps pulses from a 531~nm laser at a repetition rate of 2.5~MHz and an average power of 150~nW. This power corresponds to ${\approx}1.6 \times 10^{5}$ photons per pulse incident on the cryostat. Figures~\ref{fig:fig2}a and \ref{fig:fig2}b show the transient photoresponse for a bias of $0.9\,I_c$ at 3.7~K (blue trace)
and 10.1~K (red trace). A sharp voltage rise marks a switching event and is followed by an oscillation at
${\approx}2.2$~GHz (Figure~\ref{fig:fig2}b). Because fluctuations at the same frequency appear in the baseline before the pulse and do not change with bias current, temperature, or optical power, we attribute the oscillation to residual ringing in the readout chain.
When the device's normal-state resistance greatly exceeds the load resistance, the reset time of the
photoresponse current is determined by the series inductance of the
device and the readout network~\cite{Kerman2006,Berggren2018}. We define the reset time $\tau_{30}$ as the time for the output-pulse amplitude to fall to 30\% of its peak~\cite{Charaev2023}. In our case, the contacts ($R_c \approx 0.4$~k$\Omega$) lie in series with the microbridge inside the current-return loop; consequently, assuming they act as a frequency-independent resistance, the reset time becomes $\tau_{30} = \ln(10/3)\,L_{\mathrm{eff}}/(R_c + R_{\mathrm{load}})$~\cite{Wang2025}, where $L_{\mathrm{eff}}$ is the effective series inductance, $R_{\mathrm{load}} = 50~\Omega$ is the input impedance of the readout, and the factor $\ln(10/3)$ converts the $1/e$ time constant to the 30\% point. Averaged over many pulses, $\tau_{30} = 206 \pm 12$~ps at 3.7~K and $\tau_{30} =
268 \pm 13$~ps at 10.1~K (Figure~\ref{fig:fig2}c).
The low square count of the Fe(Te,Se) microbridge, combined with an impedance-matched coplanar-waveguide readout geometry, permits a fast reset. The kinetic inductance of the microbridge itself, estimated from
$R_{\square} \approx 417$~$\Omega/\square$ and $\Delta_0 = 1.99$~meV, is only $L_k \approx 0.37$~nH over the 8.4 squares of
the channel~\cite{Annunziata2010,Mattis1958}, which corresponds to $\tau_{30} \approx 1$~ps with the contacts in the loop and ${\approx}9$~ps for ideal contacts ($R_c \to 0$). The measured pulse shape may be influenced by the RF readout response~\cite{Incalza2026}, parasitic circuit elements, and electrothermal relaxation of the microbridge; their individual contributions cannot be separated with the present measurements. The measured $\tau_{30}$ is therefore not solely an $L/R$ time. 
The reset time is constant within uncertainty from 3.7 to 8~K and increases above 8~K (Figure~\ref{fig:fig2}c). This resembles the behavior expected of the kinetic inductance, which is nearly constant well below $T_c$ and rises steeply as $T \rightarrow T_c$ in both the BCS/Mattis--Bardeen form~\cite{Mattis1958} and the two-fluid model~\cite{Gorter1934}. However, because the kinetic inductance of the microbridge contributes only ${\approx}1$--9~ps to $\tau_{30}$, the rise above 8~K must largely reflect other temperature-dependent effects.

To quantify the timing uncertainty, we measured the jitter of the photoresponse relative to the laser
synchronization pulse by start--stop coincidence timing.
Figure~\ref{fig:fig3}a shows the normalized pulse arrival-time histograms from 3.7 to 10.1~K at a fixed bias of $0.9\,I_c$, recorded with the time tagger (10~ps bins) through a two-stage amplifier chain, whose bandwidth is limited to ${\approx}1$~GHz by the second amplifier (Supporting Information, section S1). As the temperature
increases, the peak broadens, with its centroid shifting to a longer
delay by ${\approx}250$~ps over the range 3.7--10.1~K.
The timing jitter has three main contributions: (i) electrical noise, converted into timing scatter by the finite slope of the rising edge, which a faster rise reduces~\cite{You2013}; (ii) variation in the latency between absorption and the onset of switching~\cite{Caloz2019,Vodolazov2019}; and (iii) laser and instrument jitter. The combined laser and instrument contribution, ${\approx}54$~ps full width at half maximum (FWHM), would lower the minimum measured jitter by only ${\approx}12\%$ if removed in quadrature, so we report the measured values without deconvolution (Supporting Information, section S1). Geometric jitter from signal propagation along long meanders~\cite{Calandri2016} is negligible for our 8~$\mu$m bridge.
The weak asymmetry and tail of the distributions are characteristic of contribution (ii). We extracted the FWHM of each arrival-time histogram by linear interpolation of the half-maximum crossings. Plotting the FWHM against $I_b/I_c$, the bias current $I_b$ normalized by $I_c$, separates the bias and temperature dependences of the jitter (Figure~\ref{fig:fig3}c). The jitter values measured from 3.7 to 7.0~K collapse
onto a common curve, falling from ${\approx}230$~ps at $0.6\,I_c$ to a
minimum of ${\approx}115$~ps at $0.95\,I_c$. The 8.0 and 9.0~K sets lie
systematically above this curve, and the 10.1~K set lies well above it,
remaining between 370 and 470~ps over the whole accessible bias range.

We interpret the observed timing jitter within a photo-induced electrothermal-instability model, which is fundamentally distinct from the stochastic, vortex-crossing detection mechanism commonly used to describe conventional SNSPDs~\cite{He2026,Bauer2025,Bulaevskii2012}. The microbridge switches nearly deterministically at high fluence (Figure~\ref{fig:fig4}b) and shows no recorded dark counts between $0.6\,I_c$ and $0.95\,I_c$ (Supporting Information, section S4), suggesting that optical absorption drives the superconducting state toward a deterministic instability. We
hypothesize that this absorption generates an
electronic-temperature perturbation $\delta T_{0}$, which evolves
through a current-assisted electrothermal instability governed by the
competition between Joule heating and electron--phonon cooling~\cite{Skocpol1974}.
Linearization of the electrothermal heat equation around the instability point yields an instability growth rate $\lambda\left(T,I_{b}\right)$,
such that the perturbation evolves as
$\delta T(t) = \delta T_{0}e^{\lambda t}$. The switching delay is then
\begin{equation}
t_{s} = \frac{1}{\lambda}
\ln\!\left(\frac{\delta T_{\mathrm{crit}}}{\delta T_{0}}\right),
\label{eq:delay}
\end{equation}
where $\delta T_{\mathrm{crit}}$ is the critical perturbation amplitude at which switching occurs. Fluctuations in the initial photo-induced perturbation $\delta T_{0}$ become fluctuations in the switching delay, and these set the timing jitter,
\begin{equation}
J = \frac{2\sqrt{2\ln 2}\;\sigma_{\ln \delta T_{0}}}
{\lambda\left(T,I_{b}\right)}.
\label{eq:jitter}
\end{equation}
Here, $\sigma_{\ln \delta T_{0}}$ denotes the standard deviation of the
logarithm of $\delta T_{0}$, which captures pulse-to-pulse variations in optical absorption, diffusion volume, quasiparticle generation, local disorder, and thermal coupling.
Because the bias dependences of $\lambda$ and of $\sigma_{\ln \delta T_{0}}$ cannot be separated with the present data, we absorb both into a single empirical bias factor. Combining this factor with the leading critical scaling $\lambda \propto (1 - T/T_c)$ gives a simplified expression for the timing jitter (Supporting Information, section S5),
\begin{equation}
J\left(T,I_{b}\right) = J_{0}\,
\frac{\sqrt{1 + r^{2}\left(1 - I_{b}/I_{c}(T)\right)^{2}}}
{\left(1 - \dfrac{T}{T_{c}}\right)},
\label{eq:jitter-fit}
\end{equation}
where $J_{0}$ is the intrinsic timing scale and $r$ describes the
relative instability-enhanced broadening. Fitting the measured jitter with $T_c = 13.1$~K gives $J_0 \approx 72$~ps and $r \approx 3.5$. The calculated bias-dependent jitter curves (Figure~\ref{fig:fig3}c) and arrival-time distributions
(Figure~\ref{fig:fig3}b) reproduce the main measured trends, including the broadening and the shift to longer delays with increasing temperature seen in Figure~\ref{fig:fig3}a, although the model overestimates the temperature dependence below 8~K. This agreement is consistent with an electrothermal switching mechanism but does not, by itself, exclude conventional thermal-fluctuation jitter models~\cite{Vodolazov2019}, which can produce similar monotonic trends.

A photoresponse requires enough absorbed energy to make part of the channel resistive. Figures~\ref{fig:fig4}a and \ref{fig:fig4}b show 100~$\mu$s oscilloscope records at 10.1~K for average optical powers of 50 and 170~nW, taken through the two-stage amplifier chain, so their pulse amplitudes and shapes are not directly comparable with those in Figure~\ref{fig:fig2}. At 50~nW, about half of the laser pulses produce a response above the noise floor, and the resulting pulses have widely scattered amplitudes. At 170~nW, nearly every laser pulse produces a photoresponse, forming a regular pulse train at the laser repetition period with a more uniform amplitude.
The mean pulse amplitude rises from ${\approx}18$~mV at 50~nW to ${\approx}53$~mV at 170~nW, above a ${\approx}14.5$~mV noise floor (Figure~\ref{fig:fig4}c), and follows the empirical form $A(P) = A_{\mathrm{sat}}\left[1 - \exp\left(-(P - P_{0})/P_{c}\right) \right]$, with saturated amplitude $A_{\mathrm{sat}}$ and power scale $P_c$; the extrapolated onset $P_0 \approx 35$--40~nW depends on the amplification and noise floor and is not an intrinsic threshold of the device. In a single-photon nanowire detector, the photoresponse amplitude is set by the bias current and the load impedance and is independent of absorbed power once the detection threshold is exceeded~\cite{Kerman2006,Chiles2020}; here, it continues to grow even at 170~nW, where nearly every laser pulse already switches the device.
These observations indicate that the present Fe(Te,Se) microbridge is not a single-photon detector but an energy-threshold switch. Accordingly, we report switching rates throughout and do not quote detection efficiency or other single-photon metrics, which would not be meaningful for this device~\cite{Natarajan2012}.
Figure~\ref{fig:fig4}d shows the bias dependence of the switching rate at 10.1~K for 50~nW average power at a 2.5~MHz repetition rate (${\approx}1.1\times10^{4}$ photons, or ${\approx}4.3$~fJ, absorbed per pulse; Supporting Information, section S1). The time-tagger trigger level was set above the noise level at the discriminator input; the near-zero switching rate at the lowest biases confirms that noise alone does not register counts. The switching rate remains low up to ${\approx}8$~$\mu$A, then rises steeply and saturates near 11~$\mu$A (${\approx}0.9\,I_c$). The plateau, ${\approx}1.2 \times 10^{6}$~s$^{-1}$ (${\approx}48\%$ of the repetition rate), corresponds to a per-pulse switching probability of ${\approx}0.48$, a lower bound because noise pushes many near-threshold pulses below the trigger level at 50~nW.

The reset time of our van der Waals Fe(Te,Se) photodetector is shorter than the nanosecond-scale reset times typical of established low-$T_c$ superconducting detectors (Supporting Information, Table S2). Because the device is an energy-threshold switch, it is currently best suited to classical, high-flux applications, such as cryogenic clock distribution or pulsed ranging. The timing jitter, reasonable for a first demonstration in this material system, remains far above the sub-3~ps state of the art reported for optimized, narrow-channel low-$T_c$ devices~\cite{Korzh2020}. Fast recoveries have also been reported in MgB$_2$ and cuprate detectors~\cite{Charaev2023,Cherednichenko2021,Charaev2024}, and we speculate that they reflect a general advantage of higher-$T_c$ materials: in the dirty $s$-wave limit, $L_{k\square}=\hbar R_{\square}/(\pi\Delta)$, so at a given sheet resistance a larger gap lowers the kinetic inductance per square. Our channel ($L_{k\square}\approx44$~pH) lies between MgB$_2$ (${\approx}2$~pH) and the thin, disordered films normally used for SNSPDs ($10^{2}$--$10^{3}$~pH)~\cite{Charaev2024}, combining a high sheet resistance with a small kinetic-inductance penalty (Supporting Information, section S8).

A short, low-square-count channel is normally expected to latch: the bias current returns before the hotspot has cooled, and Joule heating then sustains the resistive state~\cite{Annunziata2010b}. Our device does not latch at any bias or temperature studied, although the contact resistance shortens the electrical current-return time, which ordinarily favors latching~\cite{Wang2025}. We suggest that current diversion is the main reason for this latch-free operation. With the contacts in the loop and the bias-tee capacitor charged to $I_bR_c$ before the optical pulse arrives, a fraction $R_s/(R_s+R_c+R_{\mathrm{load}})$ of the bias current is transiently diverted into the readout, where $R_s$ is the photo-induced resistance. This fraction is ${\approx}89\%$ if the whole bridge becomes resistive ($R_s = R_N - R_c$) and ${\approx}48\%$ for an assumed one-square region ($R_s = R_{\square}$). In both cases, the remaining device current lies below the retrapping current~\cite{Kerman2009,Skocpol1974}. In NbSe$_2$ flakes, where $R_N$ and the load are comparable, even a 25--50~$\Omega$ shunt does not prevent latching~\cite{Orchin2019}. Faster hotspot cooling through phonon escape could also contribute.

A second, independently fabricated Fe(Te,Se) microbridge (Device 2; $T_c \approx 13.8$~K) showed the same latch-free behavior and a comparable reset time of ${\approx}270$~ps at 10~K and $0.95\,I_c$, with a timing jitter of $187 \pm 3$~ps at the same bias (from a Gaussian fit, rather than the half-maximum interpolation used for Device~1), lower than the 370--470~ps of Device 1 at 10.1~K (full characterization in Supporting Information, sections S6 and S7, and Table S1). The main limitations of this work are the two-probe configuration, which brings the contact resistance into the $I$--$V$ characteristics and the resistance calculation, and the acquisition bandwidth and packaging, which may limit the reported reset times and jitter; a faster readout and double-pulse measurements could reveal the intrinsic reset time.

The main factor that currently prevents single-photon detection in our Fe(Te,Se) device is its geometry. Most SNSPDs operate with a channel width of 50--150~nm~\cite{Lusche2013}, whereas ours is close to 1~$\mu$m. Single-photon detection has nevertheless been demonstrated in micrometer-wide NbN~\cite{Korneeva2018} and WSi~\cite{Chiles2020} bridges biased close to their critical current, so width alone is not the limiting factor; the switching volume and the bias point also matter. If the present threshold of ${\approx}10^{4}$ absorbed photons per pulse scales with switching volume~\cite{Semenov2001,Lusche2013,Hofherr2010}, narrowing the channel to 50--100~nm and thinning it to $\approx$5~nm would reduce it by about two orders of magnitude. Because a single photon deposits its energy locally, in a hotspot only a few tens of nanometers in size~\cite{Renema2017}, the threshold would fall by more than one further order of magnitude. Biasing closer to the critical current could then supply the remaining few-fold reduction. The steep rise of the switching rate with bias (Figure~\ref{fig:fig4}d) is consistent with a switching energy that falls with increasing bias, although at a fixed trigger level part of this rise may also reflect the growth of the pulse amplitude with bias. Because the device remains latch-free with no recorded dark counts up to $0.95\,I_c$ (Supporting Information, section S4), and its jitter is lowest at high bias (Figure~\ref{fig:fig3}c), there is room to exploit this trend further. However, any reduction in thickness must be weighed against the suppression of superconductivity reported in thin flakes of FeTe$_{0.5}$Se$_{0.5}$~\cite{Yue2016} and FeSe~\cite{Farrar2020}, although FeTe$_{0.55}$Se$_{0.45}$ flakes, close to our composition, have been reported to remain superconducting down to 5~nm~\cite{Tang2019}. A further challenge is edge quality: narrowing the width to 50--100~nm risks sidewall damage from ion milling. Fe(Te,Se) bridges defined by Ga focused-ion-beam (FIB) milling behave as Josephson weak links at widths of a few hundred nanometers~\cite{Wu2013}. If damage-free patterning techniques are developed, the fast reset and an operating temperature close to 10~K would make Fe(Te,Se) a candidate for higher-$T_c$ SNSPD architectures that detect single photons above liquid-helium temperature.

In summary, an exfoliated, \textit{h}BN-encapsulated Fe(Te,Se) microbridge operates as a fast, self-resetting optical switch up to at least 10.1~K, with sub-nanosecond reset times, timing jitter as low as 115~ps, and no need for the shunt resistors or series inductors usually used to prevent latching. Although the present device is an energy-threshold switch rather than a single-photon detector, these results identify iron-based van der Waals superconductors as a candidate platform for fast photodetectors that relax the cryogenic requirements of superconducting detection.

\section{ASSOCIATED CONTENT}
\subsection{Supporting Information}
%The Supporting Information is available free of charge at https://pubs.acs.org/doi/10.1021/acs.nanolett.XXXXXXX.
Experimental methods, including cryostat, device mounting, and optical setup; AFM thickness of Device 1; four-probe transport of an \textit{h}BN-encapsulated flake; dark-count characterization; theoretical model of the timing jitter; transport and photoresponse of Device 2; comparison between the two devices; comparison with other superconducting photodetectors (PDF)

\section{AUTHOR INFORMATION}
\subsection{Corresponding Author}
Pankaj K. Jha -- Department of Electrical Engineering and Computer Science and Institute for Quantum \& Information Sciences, Syracuse University, Syracuse, New York 13244, USA; Email: pkjha@syr.edu

\subsection{Author Contributions}
P.K.J. and A.K.P. designed research; A.K.P. and J.R. performed research; A.K.P. and S.B. contributed new analytic tools; A.K.P., P.K.J., E.G.A., and S.B. analyzed data; A.K.P. wrote the paper with input from all authors; and P.K.J. supervised the project.

\subsection{Notes}
The authors declare the following competing financial interest(s): A.K.P., J.R., and P.K.J. are named inventors on a provisional patent application filed by Syracuse University on December 4, 2025, covering part of the work reported here. E.G.A. and S.B. declare no competing interests.

\section{ACKNOWLEDGMENTS}
This research was supported in part by the National Science Foundation (NSF) under Award No.~2516447 and by the Defense Advanced Research Projects Agency (DARPA) Photon-Efficient Nanoscale Optical Metrology (PhENOM) program (No. DARPA-PA-23-03-09). S.B. acknowledges support from Worcester Polytechnic Institute (WPI).
Claude (Opus 5 and 5.5, Anthropic) was used to assist with data processing and plotting workflows in Igor Pro. ChatGPT (GPT-5 and GPT-6, OpenAI) and Claude were also used to assist with proofreading and editing the manuscript for grammar, clarity, and consistency. Claude was also used to identify some literature references. All scientific analyses, results, and interpretations were independently verified by the authors, who take full responsibility for the manuscript's content.

\section{DATA AVAILABILITY}
The data that support the findings of this study, and the code used for data acquisition and model fitting, are available from the corresponding author upon request.

\clearpage
\clearpage

\clearpage

\clearpage

\clearpage
\end{document}